\documentclass[aps,prd,twocolumn,superscriptaddress,nofootinbib,floatfix]{revtex4-2}

\usepackage{amsmath,amssymb}
\usepackage{graphicx}
\usepackage{hyperref}
\usepackage{booktabs}
\usepackage{xcolor}

\graphicspath{{figures/}{./}}
\definecolor{hgblue}{RGB}{0,90,200}

\begin{document}

\title{Testing Dynamical Dark Energy with the PRIYA-eBOSS Lyman-$\alpha$ Forest Likelihood}

\author{Helena Garc\'ia Escudero}
\affiliation{Department of Physics and Astronomy, University of Southern California, Los Angeles, CA 90089, USA}
\author{Vera Gluscevic}
\affiliation{Department of Physics and Astronomy, University of Southern California, Los Angeles, CA 90089, USA}

\author{Simeon Bird}
\affiliation{Department of Physics and Astronomy, University of California Riverside, Riverside, CA 92521, USA}

\author{Andrew B. Newman}
\affiliation{The Observatories of the Carnegie Institution for Science, 813 Santa Barbara Street, Pasadena, CA 91101, USA}

\author{Gwen C. Rudie}
\affiliation{The Observatories of the Carnegie Institution for Science, 813 Santa Barbara Street, Pasadena, CA 91101, USA}

\date{\today}

\begin{abstract}
Recent Dark Energy Spectroscopic Instrument (DESI) results show evidence for a time-evolving dark-energy equation of state when baryon acoustic oscillation (BAO) measurements are combined with cosmic microwave background and Type Ia supernova data.
Hydrodynamical simulations of three DESI Data Release 1 best-fit cosmologies in the Chevallier--Polarski--Linder parametrization predict a scale- and redshift-dependent change in the Lyman-$\alpha$ forest one-dimensional flux power spectrum, $P_{\mathrm{1D}}(k,z)$.
This offers a test of the same dynamical-dark-energy (DDE) physics that does not rely on BAO measurements.
We scale this predicted response by an amplitude $\epsilon$, apply it to the public PRIYA $\Lambda$CDM-trained emulator, and compare the result with extended Baryon Oscillation Spectroscopic Survey Data Release 14 measurements of $P_{\mathrm{1D}}$.
Setting $\epsilon=0$ recovers $\Lambda$CDM, while $\epsilon=1$ corresponds to the full DDE response.
Jointly varying the cosmological, intergalactic-medium, and data-correction parameters, we obtain $\epsilon<0.229$ at 68\% and $\epsilon<0.572$ at 95\% confidence.
The data are consistent with $\Lambda$CDM and with the milder Pantheon+-motivated signal, while the strongest, Union3-based signal is disfavored.
We show that the Lyman-$\alpha$ forest therefore provides an independent high-redshift test of evolving dark energy and a promising way to distinguish among DDE models.
\end{abstract}

\maketitle

\section{Introduction}
\label{sec:intro}

The discovery of the accelerated expansion of the Universe established the nature of dark energy as a central question in cosmology \citep{Riess:1998cb,Perlmutter:1998np}. In the standard Lambda cold dark matter ($\Lambda$CDM) model, the acceleration is attributed to a cosmological constant, $\Lambda$, whose equation of state is fixed at $w=-1$ \citep{Weinberg:1988cp,Carroll:2000fy}. This model provides an excellent description of cosmic microwave background (CMB) and large-scale-structure observations \citep{Planck:2018vyg,eBOSS:2020yzd,ACT:2025fju,SPT-3G:2025bzu}, but the physical origin of the cosmological constant and whether dark energy evolves remain open questions \citep{Ratra:1987rm,Wetterich:1987fm,Caldwell:1997ii,Copeland:2006wr,Frieman:2008sn,Weinberg:2012es}.

Recent measurements from the Dark Energy Spectroscopic Instrument (DESI) \citep{DESI:2016fyo,DESI:2022xcl,DESI:2025dr1} have made the possibility of evolution particularly relevant. A widely used minimal extension is the Chevallier--Polarski--Linder (CPL) parametrization, $w(a)=w_0+w_a(1-a)$ \citep{Chevallier:2000qy,Linder:2002et}. DESI baryon acoustic oscillation (BAO) measurements alone do not exhibit a significant preference for this model over $\Lambda$CDM, but combinations of BAO with the CMB and Type Ia supernovae (SNe) do \citep{DESI:2024mwx,DESI:2024hhd,DESI:2025zgx}. In Data Release 1 (DR1) that preference ranged from $2.5\sigma$ to $3.9\sigma$, depending on which SNe compilation was included \citep{DESI:2024mwx}. The latest Data Release 2 (DR2) analysis still finds a $2.7\sigma$ preference with DESI+CMB and a $3.2\sigma$ preference when SNe are included \citep{DESI:2025zgx,DESI:2025fii,DESI:2026lnd}.

The three SNe samples used with DESI DR1 and the CMB are Pantheon+ \citep{Brout:2022vxf}, the Dark Energy Survey Year 5 sample (DES~Y5) \citep{DES:2024jxu}, and Union3 \citep{Rubin:2023jdq}, and they lead to the distinct best-fitting values $(w_0,w_a)=(-0.827,-0.75)$, $(-0.727,-1.05)$, and $(-0.65,-1.27)$, respectively \citep{DESI:2024mwx,Garza:2026lya}. A later analysis using the Unite SNe likelihood finds $(w_0,w_a)=(-0.861,-0.60)$, closer to Pantheon+ than to DES~Y5 or Union3 \citep{Camilleri:2026rer}.

Confirming that dark energy evolves would challenge a defining assumption of $\Lambda$CDM. The dependence of the preferred parameters on the SNe compilation also makes independent tests essential \citep{Efstathiou:2024xcq,DES:2025vincenzi,DES:2025dovekie,Cortes:2024lgw,Nesseris:2026cpl,Afroz:2025iwo}.
Hydrodynamical simulations show that these cosmologies leave a distinct signature in the high-redshift intergalactic gas \citep{Garza:2026lya}, where the observables and dominant systematic uncertainties differ from those of the CMB, BAO, and SNe. Relying on these predictions, we show that the predicted signature is constrainable in current survey data.

The Lyman-$\alpha$ (Ly$\alpha$) forest provides access to this regime at $z\sim2$--$4$. Neutral hydrogen in the intergalactic medium (IGM) continuously absorbs quasar light at observed wavelengths redshifted from the rest-frame Ly$\alpha$ transition at $1216\,\text{\AA}$, producing the absorption field known as the forest \citep{Gunn:1965peterson,Lynds:1971forest,Rauch:1998xe,Meiksin:2007rz,McQuinn:2016igm}. Because each quasar spectrum samples the intervening density field continuously along the line of sight, the forest is a uniquely powerful tracer of high-redshift structure \citep{Cen:1994da,Zhang:1995xf,Hernquist:1995uma,Miralda-Escude:1995pfm,Bi:1996fh,McQuinn:2011pt}. Its one-dimensional transmitted-flux power spectrum, $P_{\mathrm{1D}}(k,z)$, is sensitive to the underlying matter distribution as well as the temperature, ionization state, and peculiar-velocity field of the gas \citep{Croft:1998fps,McDonald:1999dt,Zaldarriaga:2000mz,Croft:2000hs,McDonald:2005linear,Hui:1997eos,Gnedin:1997td}. Measurements of $P_{\mathrm{1D}}$ have consequently constrained the matter power spectrum, neutrino mass, and the thermal history of the IGM across several generations of Sloan Digital Sky Survey data \citep{McDonald:2006dr2,Seljak:2004xh,Seljak:2006bg,Palanque:2013one,Palanque:2015dr9,Chabanier:2019one,Palanque-Delabrouille:2019iyz,Goldstein:2023gnw,Rogers:2023upm,Bird:2023fps}, high-resolution quasar spectra \citep{Viel:2004bf,Viel:2013fqw,Irsic:2016xq100,Irsic:2017ixq,Walther:2017cir,Walther:2018pnn,Boera:2018vzq,Karacayli:2021jts,Villasenor:2022aiy}, and, most recently, DESI \citep{ChavesMontero:2026desidr1}. 

Larger scales are accessible in the transverse correlations of the Ly$\alpha$ forest, providing a complementary geometric probe. Ly$\alpha$ BAO was first measured with the Baryon Oscillation Spectroscopic Survey (BOSS) \citep{Slosar:2011mt,BOSS:2012gof,BOSS:2013ola}, followed by increasingly precise measurements from the extended Baryon Oscillation Spectroscopic Survey (eBOSS) \citep{Bautista:2017zgn,duMasdesBourboux:2017mrl,eBOSS:2020tmo} and DESI DR1 and DR2 \citep{DESI:2024lzq,DESI:2025zpo}. More recently, full-shape analyses have extracted Alcock--Paczyński information beyond the BAO peak, approximately doubling the information obtained from the same Ly$\alpha$ data \citep{Cuceu:2022wbd,Cuceu:2025nvl,Herbold:2026val,DESI:2026lnd}.

The latest DESI DR2 full-shape measurement at $z_{\mathrm{eff}}=2.33$ is consistent with the Planck $\Lambda$CDM prediction within $0.5\sigma$, while the best-fitting DESI+CMB $w_0w_a$ model lies about $2\sigma$ from the Ly$\alpha$ measurement \citep{DESI:2026lnd,Herrera-Alcantar:2026lya,Capozziello:2026lya}. The Ly$\alpha$ measurement on its own is therefore consistent with a $\Lambda$CDM expansion history at high redshift, although it is not yet precise enough to resolve the tension between the CMB and the distances inferred jointly from all DESI data \citep{Weiner:2026sfm}. 
\citet{Weiner:2026sfm} further showed that the CMB's contribution to the preference for CPL dynamics relies on extrapolating the linear equation of state to high redshift, where the inferred phantom behavior is most extreme, and that the residual preference derives mostly from DESI's lowest-redshift Alcock--Paczy\'nski measurements. The Ly$\alpha$ forest at $z\sim2$--$4$ probes precisely this extrapolated regime. Our analysis uses different information---the small-scale one-dimensional flux power rather than the large-scale BAO and full-shape correlations---and provides an independent test of the same high-redshift picture.

The connection between dark energy and the small-scale forest has also been explored directly. \citet{Viel:2003dde} studied constant equations of state with $w\ne-1$ and found potentially large changes in the forest optical depth and flux-power amplitude for extreme models. \citet{Coughlin:2019forest} considered evolving dark energy with high-resolution dark-matter-only simulations and a prescribed temperature--density relation. Within the parameter space allowed at the time, they found only a small effect on the flux power. These results show that detectability depends on both the cosmology and the fidelity of the gas modeling \citep{Lukic:2014gfa,Bolton:2016bfs}.

\citet{Garza:2026lya} returned to the problem after DESI using hydrodynamical simulations \citep{Schneider:2014cla,Villasenor:2020wuv} of the DESI DR1 CPL cosmologies obtained with Pantheon+, DES~Y5, and Union3.
To isolate the effect of dynamical dark energy (DDE), they compared each of those runs with a matched $\Lambda$CDM simulation with the same $\Omega_{m,0}$, $\Omega_{b,0}$, $H_0$, $n_s$, and present-day fluctuation amplitude, in which the DESI $(w_0,w_a)$ best fit is replaced by a cosmological constant, $w=-1$.

The altered expansion and growth histories change the IGM temperature, optical depth, and large-scale clustering \citep{Linder:2003dr,Linder:2005in,Hui:1997eos,Gnedin:1997td,Kulkarni:2015fga,Rorai:2017kcd}, producing a scale- and redshift-dependent change in $P_{\mathrm{1D}}$ (Sec.~\ref{sec:sims} and figure~\ref{fig:union3_R}).
The Union3 cosmology produces the largest modification from $\Lambda$CDM of the three simulated responses and provides the template studied here.

We compare that template with the eBOSS Data Release 14 (DR14) measurement of $P_{\mathrm{1D}}$ \citep{Chabanier:2019one}.
The baseline flux power is calculated with the public \texttt{lyaemu} Gaussian-process emulator, based on the PRIYA simulation suite \citep{Bird:2019emulator,Fernandez:2022mfemu,Bird:2023priya}, following the forest analysis of \citet{Bird:2023fps}.
Because \texttt{lyaemu} was trained on $\Lambda$CDM hydrodynamical simulations, we first evaluate the emulator and then apply the flux-power response of \citet{Garza:2026lya} as a multiplicative correction with amplitude $\epsilon$.
Applying that response to the public $\Lambda$CDM emulator is therefore a first-order test of their hydrodynamical result, rather than a phenomenological substitute for the hydrodynamics or an inference of $(w_0,w_a)$.
The emulator supplies the $\Lambda$CDM forest prediction, including the variation of the cosmological, IGM, feedback, and absorber-correction parameters, and we fit only the amplitude of that response.

We perform two complementary analyses.
First, we ask whether the eBOSS data can accommodate a DDE template of a specified amplitude when the cosmological, IGM, feedback, and absorber-correction parameters are held fixed.
Second, we ask how much of that response remains allowed once they are varied together, which we answer with a Markov chain Monte Carlo (MCMC) analysis.
We find that eBOSS is consistent with $\Lambda$CDM and with the milder Pantheon+-motivated signal, while the full Union3-motivated signal is disfavored.

The paper is organized as follows.
Section~\ref{sec:sims} describes the hydrodynamical simulations and the DDE signal.
Section~\ref{sec:data} presents the eBOSS data and the MCMC analysis.
Section~\ref{sec:results} presents the marginalized MCMC constraint, fixed-parameter likelihood scan, and parameter-degeneracy tests.
We discuss the physical interpretation, limitations, and prospects for improved simulations in Sec.~\ref{sec:discussion}.
Section~\ref{sec:conclusions} provides a self-contained summary of the analysis and the main conclusions.
Appendices~\ref{app:diagnostics}, \ref{app:epsilon_sn}, and \ref{app:triangles} provide goodness-of-fit diagnostics, the Pantheon+ and DES~Y5 amplitude fits, and the full parameter posteriors.

\section{DDE Model}
\label{sec:sims}

We adopt the CPL equation of state \citep{Chevallier:2000qy,Linder:2002et}
\begin{equation}
    w(a) = w_0 + w_a(1-a),
    \label{eq:cpl}
\end{equation}
and take as our fiducial template the DESI DR1 Union3 best-fit cosmology simulated by \citet{Garza:2026lya},
\begin{equation}
    (w_0,w_a)=(-0.65,-1.27),
    \label{eq:union3_w0wa}
\end{equation}
with $\Omega_{m,0}=0.3230$ and $H_0=66.53\,\mathrm{km}\,\mathrm{s}^{-1}\,\mathrm{Mpc}^{-1}$ (DESI+CMB+Union3).
Table~\ref{tab:cpl} lists that cosmology together with the two weaker DESI DR1 CPL fits they simulate:
Pantheon+ with $(w_0,w_a)=(-0.827,-0.75)$ and DES~Y5 with $(w_0,w_a)=(-0.727,-1.05)$.
Throughout, ``the Union3 template'' means this CPL Union3 best-fit shape from DESI DR1.

\begin{figure}[t]
\includegraphics[width=\columnwidth]{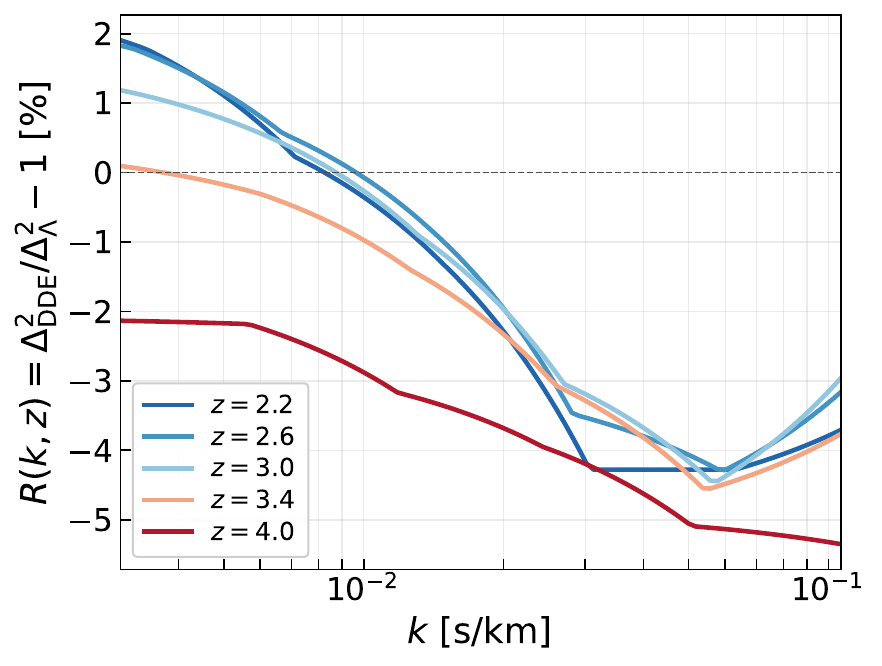}
\caption{\label{fig:union3_R}Fractional change in the one-dimensional transmitted-flux power, $R(k,z)$, for the DESI DR1 CPL Union3 cosmology relative to its matched $\Lambda$CDM simulation.
The curves are reconstructed from the hydrodynamical results of \citet{Garza:2026lya} and are displayed as percentages at selected redshifts.
Positive values indicate more flux power in the DDE simulation and negative values indicate less.
The changing sign with scale and redshift distinguishes the response from a simple amplitude or tilt. }
\end{figure}

\citet{Garza:2026lya} compare each DDE simulation with a matched $\Lambda$CDM simulation having the same $\Omega_{m,0}$, $\Omega_{b,0}$, $H_0$, $n_s$, and $z=0$ matter power spectrum amplitude, $\sigma_8$.
Their reported template is the fractional departure of the dimensionless transmitted-flux power,
\begin{equation}
    R(k,z) \equiv
    \frac{\Delta^2_{F,\mathrm{DDE}}(k,z)}
         {\Delta^2_{F,\Lambda\mathrm{CDM}}(k,z)} - 1,
    \label{eq:Rdef}
\end{equation}
for the DESI+CMB+Union3 cosmology at discrete redshift nodes spanning $z\approx 1.3$--$4.0$.
We reconstruct the published response curves on a common logarithmic $k$ grid and interpolate them in scale and redshift.
Importantly, $R(k,z)$ is not a uniform normalization shift or a constant tilt. Instead, its sign and amplitude vary coherently with both scale and redshift; see Figure~\ref{fig:union3_R} for illustration. The main effects of DDE are: i) a suppression of small-scale power that results from a slightly warmer IGM in DDE cosmologies (because of the reduced expansion rate at late times), and ii) a change in growth rate that alters the tilt of the power spectrum in a $z$-dependent manner, as illustrated in Figure~\ref{fig:union3_R} and discussed in \citet{Garza:2026lya}.  

\begin{figure*}[t]
\includegraphics[width=0.9\textwidth]{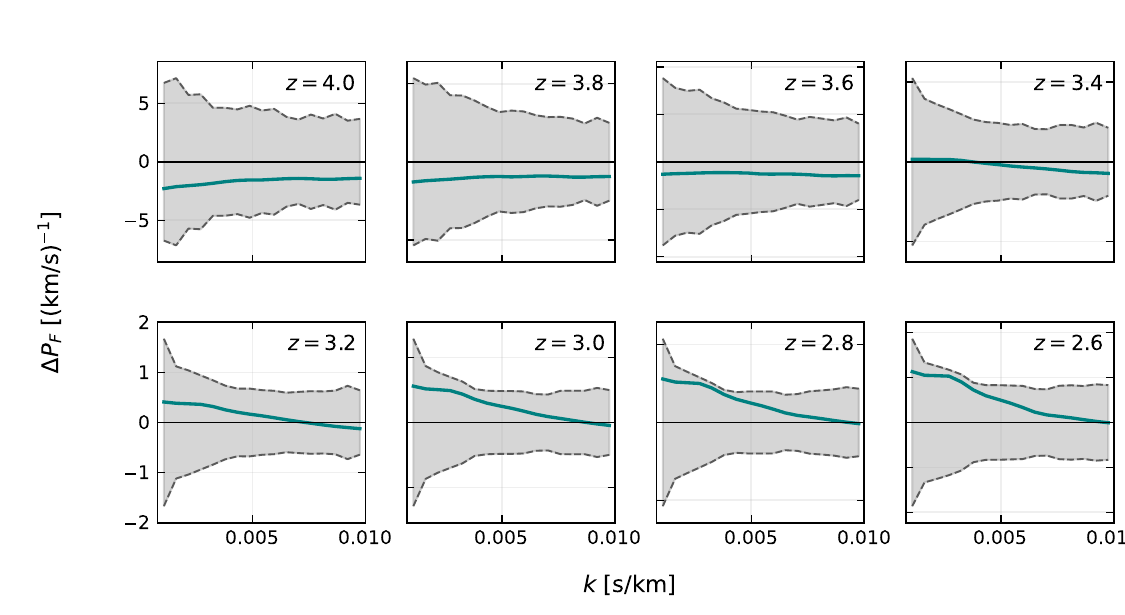}
\caption{\label{fig:difference}Predicted change in the one-dimensional transmitted-flux power,
$\Delta P_F=P_{\mathrm{DDE}}-P_{\Lambda\mathrm{CDM}}$, in $\mathrm{km}\,\mathrm{s}^{-1}$, between the full-strength DESI DR1 CPL Union3 cosmology ($\epsilon=1$) and $\Lambda$CDM.
Each panel is one eBOSS redshift in $2.6\leq z\leq4.0$, shown over $k\leq0.01\,\mathrm{s\,km^{-1}}$, with a different vertical scale in each row.
The bins at $z=2.2$ and $2.4$ are excluded from the fit, and those at $z\geq4.2$ are excluded from the DDE fit because the template is not available there.
The teal curves are the $\epsilon=1$ prediction obtained by applying the hydrodynamical flux-power response of \citet{Garza:2026lya} to the $\Lambda$CDM-trained emulator, including the eBOSS nuisance corrections.
The grey regions show the pointwise $\pm1\sigma$ eBOSS DR14 measurement errors, $\sigma_i=\sqrt{C_{ii}}$ \citep{Chabanier:2019one}, centered on zero only to provide a visual scale.
They include the diagonal variances of the covariance but omit off-diagonal correlations between bins, and they are not uncertainties on $\Delta P_F$.
Because neighboring $k$ bins are correlated, the number of points at which the template appears larger or smaller than the grey band cannot be interpreted as a detection significance.
All quantitative results use the full covariance.}
\end{figure*}

We treat this full hydrodynamical response as one fixed $(k,z)$ template and parametrize its imprint on the emulator flux power with
\begin{equation}
    T(k,z;\epsilon) = 1 + \epsilon\, R(k,z),
    \label{eq:template}
\end{equation}
where $\epsilon$ scales the fixed Union3 pattern $R(k,z)$.
Setting $\epsilon=0$ returns the baseline $\Lambda$CDM emulator prediction, and $\epsilon=1$ applies the full effect expected from the Union3 best-fit CPL parameters \citep{Garza:2026lya}.
Figure~\ref{fig:difference} shows the resulting change in the eBOSS flux power at $\epsilon=1$, compared with the diagonal eBOSS uncertainties.
We sample $\epsilon\in[0,2]$ using MCMC to allow modest excursions beyond the theory normalization. Negative values are not sampled because $\epsilon<0$ would reverse the sign of the simulated response and has no physical counterpart in these models.
In the joint fit, $\epsilon$ quantifies the amplitude of this single template, coherent in redshift and scale, that remains after the standard forest parameters have adjusted.

The Pantheon+ and DES~Y5 simulations produce a scale- and redshift-dependent pattern similar to that of Union3 to a good approximation, and they are reproduced by rescaling that template to effective amplitudes $\epsilon \approx0.36$ and $0.71$, respectively (Table~\ref{tab:cpl}).
After this constant rescaling, residual shape differences are typically below $10\%$ for Pantheon+ and $4\%$ for DES~Y5, and the fitting procedure is given in Appendix~\ref{app:epsilon_sn}.\footnote{The later Unite SNe likelihood \citep{Camilleri:2026rer} lies closer to Pantheon+ than to DES~Y5 or Union3 and could produce a comparably weak forest response. We do not assign it an $\epsilon$, because \citet{Garza:2026lya} did not include a template for this updated set of cosmological parameters to validate against.}

\begin{table}[t]
\caption{\label{tab:cpl}CPL parameters and effective template amplitudes for the three DESI DR1 $w_0w_a$ cosmologies simulated by \citet{Garza:2026lya}, together with the later Unite result \citep{Camilleri:2026rer}.
$H_0$ is in $\mathrm{km}\,\mathrm{s}^{-1}\,\mathrm{Mpc}^{-1}$.
The first three rows use DESI DR1+CMB and the named SNe sample.
The Unite row uses a later combination of Unite, CMB, and BAO data and is shown only for context. It was not simulated by \citet{Garza:2026lya}.
The unanchored Unite Hubble diagram does not itself determine $H_0$.
The effective amplitude $\epsilon$ is obtained by fitting each simulated response with the Union3 shape as described in Appendix~\ref{app:epsilon_sn}.
No value is assigned to Unite because it has not been simulated.}
\begin{ruledtabular}
\begin{tabular}{l c c c c c}
SNe sample & $w_0$ & $w_a$ & $\Omega_{m,0}$ & $H_0$ & $\epsilon$\\
\midrule
Pantheon+ & $-0.827$ & $-0.75$ & $0.3085$ & $68.03$ & $0.36$ \\
DES~Y5 & $-0.727$ & $-1.05$ & $0.3160$ & $67.24$ & $0.71$ \\
Union3 & $-0.65$ & $-1.27$ & $0.3230$ & $66.53$ & $1$ \\
Unite & $-0.861$ & $-0.60$ & $0.305$ & -- & -- \\
\end{tabular}
\end{ruledtabular}
\end{table}

The public \texttt{lyaemu} code is a Gaussian-process interpolator trained on $\Lambda$CDM hydrodynamical simulations: it maps sampled cosmology and IGM parameters to a predicted $P_F$ without rerunning those simulations \citep{Heitmann:2008eq,Rasmussen:2006gp,Bird:2019emulator,Fernandez:2022mfemu,Bird:2023priya}.
We evaluate the existing $\Lambda$CDM emulator, multiply its prediction by the flux-power response of \citet{Garza:2026lya} at each $(k,z)$ [Eq.~(\ref{eq:template})], and fit only the amplitude of that response.
The existing PRIYA emulator does not self-consistently model DDE, and so any second-order effects of modified IGM astrophysics on the flux power spectrum are neglected in this procedure.\footnote{For example, if DDE changes the morphology of the helium reionization bubbles, as a result of the changed expansion rate.} Since the best-fit DDE models are close to $\Lambda$CDM, and since we marginalize out the uncertain astrophysics affecting the IGM temperature, we expect these effects to be small.

\section{Data and method}
\label{sec:data}
\label{sec:methods}

Our observational input is the eBOSS DR14 measurement of the one-dimensional transmitted-flux power spectrum, $P_{\mathrm{1D}}(k,z)$, and its covariance \citep{Chabanier:2019one}.
The data contain 35 wavenumber bins over approximately $0.001\lesssim k\lesssim0.02\,\mathrm{s\,km^{-1}}$ in each redshift bin from $z=2.2$ to $4.6$, with spacing $\Delta z=0.2$.
We retain the published correlations between wavenumber bins rather than treating the measurements as independent, which is particularly important as the individual modes in this measurement are highly correlated.

We restrict this analysis to eBOSS for two reasons.
First, the \texttt{lyaemu} likelihood, including its treatment of resolution, noise, and contaminants, has been built and validated for eBOSS \citep{Bird:2023fps}.
DESI DR1 $P_{\mathrm{1D}}$ measurements have recently become available \citep{Ravoux:2025uik,Karacayli:2025svi} and have been analyzed with an independent emulator \citep{ChavesMontero:2026desidr1}, but adapting our likelihood to those measurements and their systematics is ongoing work, and the existing DESI likelihoods do not produce tighter constraints.
Second, high-resolution spectra \citep{Irsic:2016xq100,Walther:2017cir,Karacayli:2021jts} reach $k>0.02\,\mathrm{s\,km^{-1}}$, where the thermal suppression in $R(k,z)$ is largest, but have significantly larger statistical errors and thus will not meaningfully improve constraining power.

In our data analyses we use the restricted redshift range $z\geq2.6$, following the preferred configuration of \citet{Bird:2023fps}.
That work compared the full and restricted redshift ranges and identified an internal tension driven by the $z=2.2$ and $2.4$ bins.
Because these two bins have small statistical errors, including them pulls the best fit toward a region that describes the higher-redshift data less well.
Our redshift cut therefore follows a data-consistency choice made in previous analyses independently of the DDE template.
For the DDE chain we further restrict the fit to $z\leq4.0$, because the template of \citet{Garza:2026lya} is not available at higher redshift. The $\Lambda$CDM reference chain uses the full $2.6\leq z\leq4.6$ range of \citet{Bird:2023fps}.
No external cosmological or IGM-temperature data \citep{Becker:2010cu,Hiss:2017qyw,Gaikwad:2021thermal} are included, so the constraint on $\epsilon$ comes from eBOSS alone.

Following \citet{Bird:2023fps}, at each redshift bin we convert native $k$ to $\mathrm{s\,km^{-1}}$ using $H(z)$ from the sampled $h$ and $\Omega_m h^2$, multiply the native flux power by $T$, rebin to the eBOSS $k$ grid, and then apply the correction models for damped Lyman-$\alpha$ absorbers (DLAs), correlated absorption from doubly ionized silicon (Si\,\textsc{iii}), and Lyman-limit systems (LLSs) \citep{McDonald:2004xp,McDonald:2006dr2,Font-Ribera:2012fcs,Rogers:2018high}.
The modified likelihood extends the \citet{Bird:2023fps} forest pipeline and is interfaced to Cobaya \citep{Lewis:2002cosmo,Lewis:2013hha,Torrado:2021cobaya}.
A Fisher forecast, used as a consistency test, is reported in Appendix~\ref{app:diagnostics}.

We run Cobaya chains for the $\Lambda$CDM case (with $\epsilon=0$), and for the DDE case with $\epsilon$ treated as a free parameter. 
All chains use the \texttt{lyaemu} Gaussian-process emulator \citep{Bird:2019emulator} within our modified likelihood, with ranges of all parameters specified in Table~\ref{tab:priors}.
Convergence is assessed with the Gelman--Rubin statistic \citep{Gelman:1992zz}, and the primary covariance-boost chain (see below) and the $\Lambda$CDM reference chain both reach $R-1\leq0.010$.

We employ the eBOSS DR14 covariance of \citet{Chabanier:2019one}, with the following modification. Since the Union3 template is available only for $k\gtrsim 0.003\,\mathrm{s\,km^{-1}}$, and eBOSS data extend to larger scales, we set $T=1$ on scales for which we have no forward model, and multiply the covariance of the four lowest-$k$ points in each redshift slice by $1000$.
This raises their errors by a factor of $\sim30$ and effectively removes them from the fit.\footnote{This is also appropriate because these bins are strongly affected by systematic uncertainties from DLA contamination and continuum fluctuations \citep{McDonald:2004xp,Font-Ribera:2012fcs,Rogers:2018high,Palanque:2013one,Chabanier:2019one}.} We refer to this as the \textit{covariance-boost} approach and use it throughout our DDE analyses. The boost is needed only when the template is applied: the $\Lambda$CDM model is defined on all scales, so the $\Lambda$CDM chain retains these bins and uses the standard covariance, as in \citet{Bird:2023fps}.\footnote{We also ran the DDE analysis with the unmodified covariance, which retains these bins with $T=1$. It gives a nearly identical $\epsilon$ constraint, and its absorber amplitudes match those of the $\Lambda$CDM chain (Appendix~\ref{app:triangles}).}

\begin{table}[t]
\caption{\label{tab:priors}Priors used in the Cobaya MCMC.
Flat intervals $\mathcal{U}$ are the \texttt{lyaemu} emulator bounds after the helium-reionization-history cuts of \citet{Bird:2023fps} ($z_i^{\mathrm{He\,II}}\leq 4.1$, $z_f^{\mathrm{He\,II}}\geq 2.6$), together with the eBOSS data-correction ranges.
Gaussian priors $\mathcal{N}(\mu,\sigma)$ on $h$ and $f_{\mathrm{BH}}$ are applied in addition to those flat bounds.
The $\Lambda$CDM chain fixes $\epsilon=0$; DDE chains sample $\epsilon\in[0,2]$.}
\begin{ruledtabular}
\begin{tabular}{l c}
Parameter & Prior \\
\midrule
$\epsilon$ & $\mathcal{U}[0,2]$ (fixed to $0$ in $\Lambda$CDM) \\
$d\tau_0$ & $\mathcal{U}[-0.4,0.25]$ \\
$\tau_0$ & $\mathcal{U}[0.75,1.25]$ \\
$n_s$ & $\mathcal{U}[0.80,1.05]$ \\
$A_{\mathrm P}\times 10^{9}$ & $\mathcal{U}[1.2,2.6]$ \\
$z_i^{\mathrm{He\,II}}$ & $\mathcal{U}[3.5,4.1]$ \\
$z_f^{\mathrm{He\,II}}$ & $\mathcal{U}[2.6,3.2]$ \\
$\alpha_q$ & $\mathcal{U}[1.3,3.0]$ \\
$h$ & $\mathcal{U}[0.65,0.75]$ and $\mathcal{N}(0.70,0.015)$ \\
$\Omega_m h^2$ & $\mathcal{U}[0.140,0.146]$ \\
$z_{\mathrm{Hi}}$ & $\mathcal{U}[6.5,8.0]$ \\
$f_{\mathrm{BH}}$ & $\mathcal{U}[0.03,0.07]$ and $\mathcal{N}(0.05,0.005)$ \\
$a_{\mathrm{LLS}}$ & $\mathcal{U}[-1.0,1.0]$ \\
$a_{\mathrm{DLA}}$ & $\mathcal{U}[-0.3,0.3]$ \\
$f_{\mathrm{SiIII}}$ & $\mathcal{U}[-0.03,0.03]$ \\
\end{tabular}
\end{ruledtabular}
\end{table}

\section{Results}
\label{sec:results}

\begin{figure}[t]
\centering
\includegraphics[width=\columnwidth]{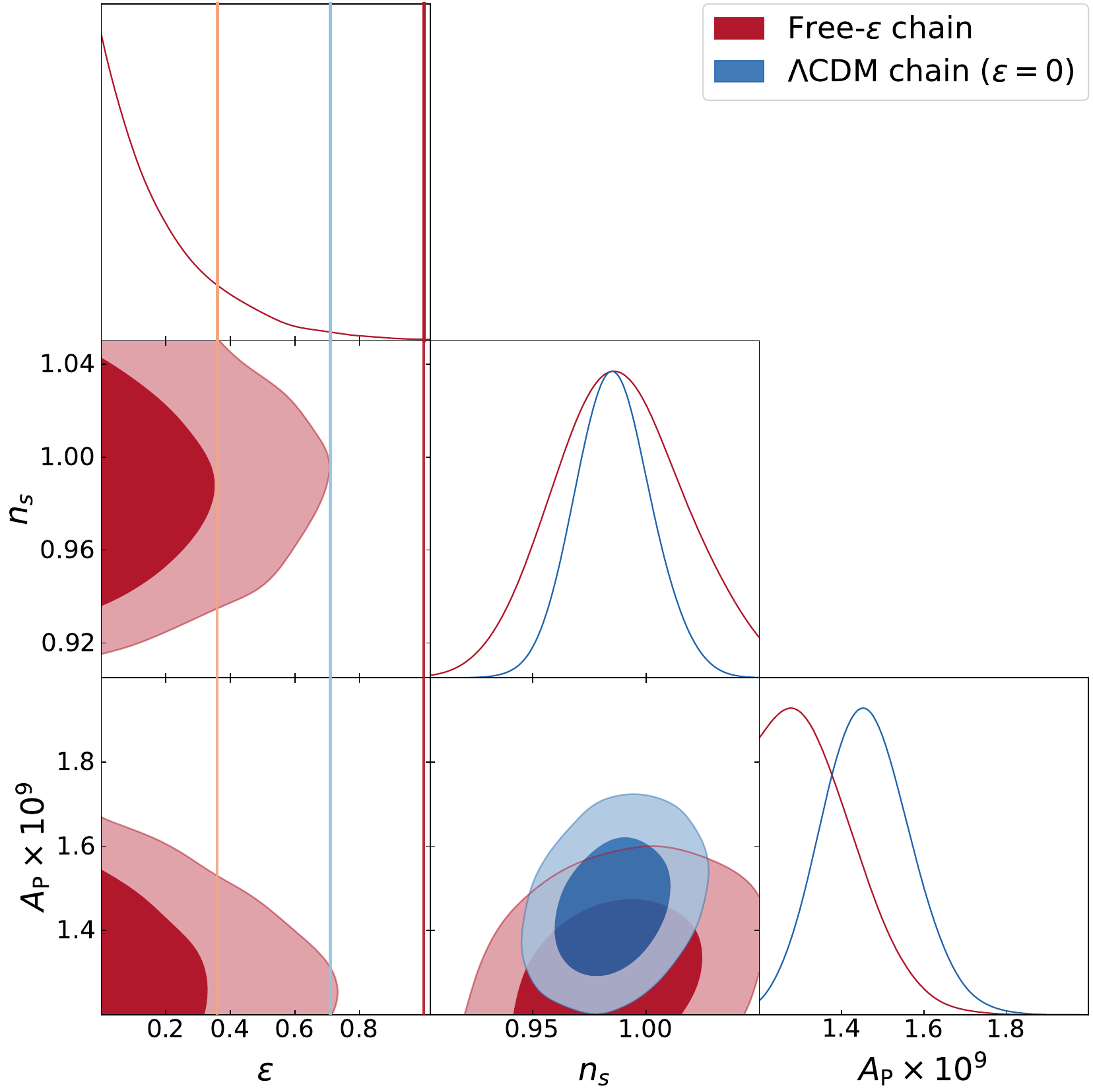}
\caption{\label{fig:cosmo}Marginalized one-dimensional posteriors and 68\% and 95\% credible-level contours for the DDE-template amplitude $\epsilon$, scalar spectral index $n_s$, and primordial linear-power amplitude $A_{\mathrm P}\times10^9$.
Red denotes the DDE chain with $\epsilon$ free and $2.6\leq z\leq4.0$, while blue denotes the $\Lambda$CDM reference chain with $\epsilon=0$, which uses the standard eBOSS covariance in the configuration of \citet{Bird:2023fps}.
Vertical lines on the $\epsilon$ posterior mark the same SNe amplitudes as in Figure~\ref{fig:sn_deltaP}: Pantheon+ (orange, $\epsilon\approx0.36$), DES~Y5 (blue, $\epsilon\approx0.71$), and Union3 (red, $\epsilon=1$).
The displayed ranges are limited by the emulator parameter bounds.
The triangle plot containing all sampled parameters is shown in Appendix~\ref{app:triangles}, figure~\ref{fig:app_dde_full}.}
\end{figure}

We now perform the full eBOSS data likelihood analysis, varying $\epsilon$ and all cosmological, IGM, feedback, and data-correction parameters as free parameters of the fit.
Our key result is illustrated in Figure~\ref{fig:cosmo} which compares the marginalized posteriors for $\epsilon$, the primordial power amplitude $A_{\mathrm P}$ (at the emulator pivot scale $k_{\mathrm P}=0.78\,\mathrm{Mpc}^{-1}$), and the spectral index $n_s$ for DDE and $\Lambda$CDM chains. We note that the $\Lambda$CDM run uses the standard eBOSS covariance, while the DDE run uses the covariance-boost which effectively removes the four lowest-$k$ bins from the fit and is restricted to $z\leq4.0$.
The full marginalized posterior, the credible intervals, and MAP values for all parameters are presented in Appendix~\ref{app:triangles} in Table~\ref{tab:map} and figure~\ref{fig:app_dde_full}.

We find that the posterior probability distribution peaks near the prior boundary with the maximum a posteriori (MAP) value of $\epsilon=0.009$. 
We therefore report the following upper limits, calculated with \textsc{GetDist} \citep{Lewis:2019xzd}:
\begin{equation}
    \epsilon < 0.229 \ \ (68\%), \qquad \epsilon < 0.572 \ \ (95\%).
    \label{eq:epsilon}
\end{equation}

The two chains are broadly consistent in $n_s$ and $A_{\mathrm P}$, with the DDE posterior admitting a slightly larger range of $n_s$ values at the high end. This can be understood as the higher $n_s$ and the DDE template have nearly opposite effects on the tilt of the flux power spectrum---the addition of DDE response allows data to tolerate higher $n_s$. At the same time, 
neither $n_s$ nor $A_{\mathrm P}$ are strongly correlated with $\epsilon$---the Pearson coefficients satisfy $|r|\lesssim0.1$ between $\epsilon$ and either $n_s$ or $A_{\mathrm P}$ \citep{Pearson:1895corr,Trotta:2008qt,Lewis:2019xzd}.
All other cosmological and IGM parameters agree between the two runs to within $1\sigma$, with the notable exceptions of the absorber amplitudes $a_{\mathrm{LLS}}$ and $a_{\mathrm{DLA}}$, which are constrained mainly by the excluded low-$k$ bins. We discuss this particular degeneracy in Appendix~\ref{app:triangles}.

\begin{figure*}[t]
\includegraphics[width=\textwidth]{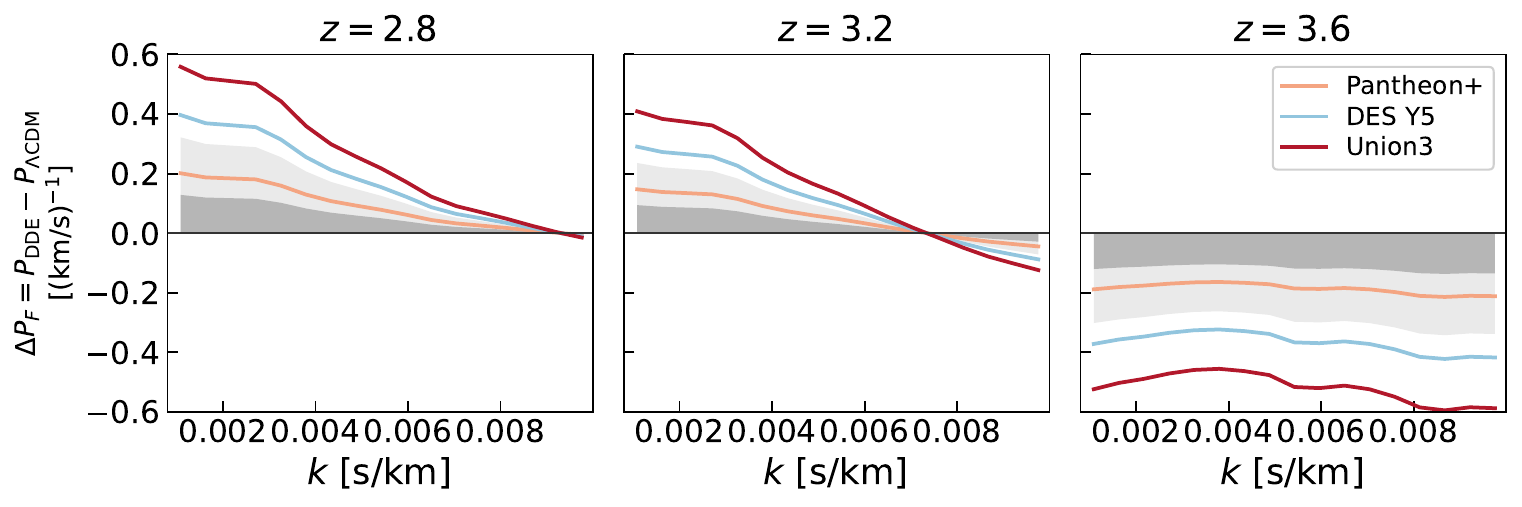}
\caption{\label{fig:sn_deltaP}Predicted change in the eBOSS one-dimensional flux power,
$\Delta P_F\equiv P_{\mathrm{DDE}}-P_{\Lambda\mathrm{CDM}}$, in $\mathrm{km}\,\mathrm{s}^{-1}$, at $z=2.8$, $3.2$, and $3.6$ and $k\leq0.01\,\mathrm{s\,km^{-1}}$.
The non-$\epsilon$ parameters are fixed to the MAP of the $\Lambda$CDM reference chain.
Solid curves use the Union3 flux-power response of \citet{Garza:2026lya}, rescaled to the effective amplitudes of the DESI DR1 SNe combinations: Pantheon+ (orange, $\epsilon\approx0.36$), DES~Y5 (blue, $\epsilon\approx0.71$), and Union3 (red, $\epsilon=1$).
Dark and light grey regions show the flux-power shifts allowed by the 68\% and 95\% upper limits, $0\leq\epsilon<0.229$ and $0\leq\epsilon<0.572$, from the primary covariance-boost MCMC.
Unite is not shown because no Unite-specific Ly$\alpha$ hydrodynamical response is available.}
\end{figure*}

To relate the constraint to the DESI models, we compare it with the effective amplitudes in Table~\ref{tab:cpl}.
The Pantheon+ amplitude, $\epsilon\approx0.36$, lies above the 68\% upper limit but below the 95\% upper limit.
The DES~Y5 proxy, $\epsilon\approx0.71$, and the full Union3 amplitude, $\epsilon=1$, are disfavored and lie outside of the 95\% upper limits.
Figure~\ref{fig:sn_deltaP} shows the three SNe cosmologies as $\Delta P_F$ curves on the Union3 $R(k,z)$ shape, together with the 68\% and 95\% bands on $\epsilon$: the 68\% band lies below all three curves, and the 95\% band reaches the Pantheon+ curve but not DES~Y5 or Union3.

Finally, we perform a simple fixed-parameter test to confirm the sensitivity of eBOSS data to the DDE template specifically. Namely, we evaluate
\begin{equation}
    \chi^2 = \bigl(\mathbf{P}_{\mathrm{data}}-\mathbf{P}_{\mathrm{model}}\bigr)^{\mathsf T}\mathbf{C}^{-1}\bigl(\mathbf{P}_{\mathrm{data}}-\mathbf{P}_{\mathrm{model}}\bigr)
    \label{eq:chi2}
\end{equation}
at fixed values of $\epsilon$ with all other parameters held at the $\Lambda$CDM MAP (Table~\ref{tab:map}), using the same redshift cut and covariance as the main analysis ($2.6\leq z\leq4.0$, with $N_{\mathrm{data}}=280$ data points, of which $N_{\mathrm{eff}}=248$ remain after excluding the 32 inflated bins).
We find that the fit worsens steadily as $\epsilon$ increases: relative to $\epsilon=0$, we find $\Delta\chi^2=11.2$ at $\epsilon=0.5$ and $30.7$ at $\epsilon=1$, corresponding to $\chi^2/N_{\mathrm{eff}}=1.09$, $1.14$, and $1.22$.
Most of this $\Delta\chi^2$ comes from $z=4.0$ and $3.8$ (Table~\ref{tab:chi2_z}).
Within the prior range, $\chi^2$ along this line is lowest at $\epsilon=0$, consistent with the MAP of the full analysis.
This agreement shows that freeing the other forest parameters does not shift the preferred value of $\epsilon$, although it broadens the allowed range, while the rapid growth of $\chi^2$ towards $\epsilon=1$ confirms the sensitivity of eBOSS to the Union3 template we reported above.
For the full DDE analysis, the MAP gives $\chi^2=261.1$ with the boosted covariance. Excluding the 32 inflated bins leaves $N_{\mathrm{eff}}=248$ data points, so $\chi^2/N_{\mathrm{eff}}=1.05$.

\section{Discussion}
\label{sec:discussion}

We found that the eBOSS Ly$\alpha$ forest data are not merely compatible with $\Lambda$CDM, but are also sensitive enough to discriminate between the three DDE cosmologies implied by DESI combined with different supernova catalogues.
The strongest Union3-based response is disfavored, the DES~Y5-like response lies beyond our 95\% limit, and only the mildest, Pantheon+-like signal remains allowed.
In other words, current small-scale forest data already select among the dark-energy solutions favored by different SNe compilations, using information independent of the distance measurements that drive the preference for evolution. 
In the Fisher forecast, no single redshift slice dominates this sensitivity (Appendix~\ref{app:diagnostics}).
As shown in Sec.~\ref{sec:results}, the forest-parameter effects on $P_{\mathrm{1D}}$ are separable from the cumulative DDE response, and the cosmological and IGM best fits remain close to their $\Lambda$CDM values.
Physically, this separation arises because the DDE response combines a thermal suppression of small-scale power with a growth-driven change in tilt, so that its sign changes with scale and evolves with redshift. None of the standard mean-flux, thermal-history, primordial, or absorber parameters produces such a pattern (Appendix~\ref{app:triangles}).

This conclusion is consistent with the independent DESI DR2 Ly$\alpha$ BAO and full-shape result at $z_{\mathrm{eff}}=2.33$, which places the high-redshift expansion history close to Planck $\Lambda$CDM \citep{DESI:2026lnd}.
The two analyses use different Ly$\alpha$ information: the large-scale measurement is primarily geometric, whereas $P_{\mathrm{1D}}$ probes small-scale clustering and gas physics.
\citet{Weiner:2026sfm} examined the origin of this preference using background distances alone. The CMB contribution to the preference for CPL arises from the models' extrapolated, phantom-like behavior at high redshift, which they use to reconcile BAO and CMB distances, while the remaining preference comes mainly from the two lowest-redshift DESI measurements. Our analysis probes this same matter-dominated, high-redshift regime with independent information, through the growth and thermal history of the IGM rather than distances, and finds no preference for the DDE response.
It therefore offers a way to distinguish the high-redshift behavior of CPL models, which in the analysis of \citet{Weiner:2026sfm} mediates much of the BAO--CMB tension, from alternative high-redshift explanations of that tension. 

Testing changes in the template shape across the wider DDE and astrophysical parameter space is outside the scope of this work. Because this is a first-order calculation, we also do not propagate uncertainties on $R(k,z)$ from the simulations or from the reconstruction of the published curves.
In this setup $\epsilon$ measures the amplitude of the predicted forest response rather than $(w_0,w_a)$ directly, the conversion from $h\,\mathrm{Mpc}^{-1}$ to $\mathrm{s\,km^{-1}}$ still uses the sampled $\Lambda$CDM-trained $H(z)$, and the SNe comparisons are approximate rescalings, with Unite still lacking a forest simulation.
The available simulation suite was not designed as a training grid over $(w_0,w_a)$, ultraviolet-background histories, thermal histories, or feedback prescriptions, and it does not provide the response below $k\simeq0.003\,\mathrm{s\,km^{-1}}$ or above $z=4$.

The forest's broad redshift reach, many correlated scale measurements, and sensitivity to both growth and gas physics make it a valuable independent probe of any dynamical-dark-energy interpretation.
We leave a larger suite spanning DDE parameters and IGM histories, a DDE-trained emulator, and analyses with DESI and high-resolution $P_{\mathrm{1D}}$ (Sec.~\ref{sec:data}) for future work \citep{Walther:2020hmb,Pedersen:2020kaw,Cabayol-Garcia:2023yxy,Walther:2024emu,Ravoux:2025uik,Karacayli:2025svi,ChavesMontero:2026desidr1}.

\section{Summary and conclusions}
\label{sec:conclusions}
We have tested whether DESI-motivated DDE leaves a measurable imprint on the high-redshift Ly$\alpha$ forest.
Combinations of DESI BAO with the CMB and SNe prefer a time-dependent equation of state, but that preference depends both on the SNe compilation and on the extrapolated high-redshift behavior of the CPL models, so independent tests are essential. 
$P_{\mathrm{1D}}$ is well suited to that role: it is sensitive to small-scale clustering and IGM physics rather than to the distances that currently favor evolution, and its dominant systematics differ from those of the CMB, SNe, and BAO.

The hydrodynamical simulations of \citet{Garza:2026lya} predict a specific scale- and redshift-dependent change in $P_{\mathrm{1D}}$ for the DESI DR1 dynamical dark energy (DDE) cosmologies, largest for the DESI+CMB+Union3 CPL fit, $(w_0,w_a)=(-0.65,-1.27)$, whose parameters are furthest from $\Lambda$CDM.
We applied that response to the public $\Lambda$CDM \texttt{lyaemu} emulator \citep{Bird:2019emulator,Bird:2023fps} as $T=1+\epsilon R$ and compared it with eBOSS DR14 $P_{\mathrm{1D}}$ at $2.6\leq z\leq4.0$ \citep{Chabanier:2019one}, so that $\epsilon=0$ recovers $\Lambda$CDM and $\epsilon=1$ applies the full response of this Union3 cosmology.

This model is an approximation to a simulation-based emulator which self-consistently varies IGM, cosmological and dynamical dark energy parameters within a Latin Hypercube. It assumes that the response of the Lyman-$\alpha$ forest to DDE is independent of the other cosmological parameters. However, we expect that this is a reasonable approximation, given that the redshift and scale evolution of the DDE response does not resemble that to the other parameters, and that the effect on the forest is maximally a few percent.

Our results show that eBOSS $P_{\mathrm{1D}}$ is already sensitive to DESI-motivated DDE models at high redshift.
Our central result implies that eBOSS is consistent with $\Lambda$CDM and \textit{disfavors} the simulated forest response of the Union3 DESI fit for DDE, while the Pantheon+ DDE case remains compatible with eBOSS data at 95\% confidence. We obtain upper limits $\epsilon<0.229$ at 68\% and $\epsilon<0.572$ at 95\%.

That bound is not absorbed by $n_s$ or $A_{\mathrm P}$, and the remaining cosmological and IGM best fits stay close to their $\Lambda$CDM values.
These results constrain the amplitude of a specific simulated response rather than $(w_0,w_a)$ directly, and they rest on a single IGM history and on eBOSS data alone.
The same high-redshift picture is seen in DESI DR2 Ly$\alpha$ BAO and full-shape measurements at $z_{\mathrm{eff}}=2.33$, which remain close to Planck $\Lambda$CDM \citep{DESI:2026lnd}.

Forthcoming DESI data releases will provide a substantially more precise $P_{\mathrm{1D}}$ sample than eBOSS \citep{Karacayli:2024desi,Ravoux:2023edr,Ravoux:2025uik,Karacayli:2025svi,ChavesMontero:2026desidr1}, and future spectroscopic surveys such as Spec-S5 will increase the number and quality of forest sightlines well beyond DESI \citep{Besuner:2025specs5,Spec-S5:2026rlm}. Combined with DDE-trained emulators, those data will substantially sharpen the test developed here.
The Ly$\alpha$ forest is therefore a promising complementary high-redshift probe of whether a DDE-shaped signal is required or whether the IGM remains consistent with $\Lambda$CDM.

\begin{acknowledgments}

This publication was made possible through the support of Grant 63667 from the John Templeton Foundation.
The opinions expressed in this publication are those of the authors and do not necessarily reflect the views of the John Templeton Foundation.
VG is additionally supported by the Research Corporation for Science Advancement Cottrell Scholar Program, the IBM Einstein Fellowship at the Institute for Advanced Study, and the NSF
CAREER Grant No. PHY-2239205. SB acknowledges funding from NSF AST-2509639. 
The authors acknowledge the Center for Advanced Research Computing (CARC) at the University of Southern California for providing computing resources that have contributed to the research results reported within this publication. URL: \url{https://carc.usc.edu}.
We thank Diego Garza, Ryan Keeley and Zachary Weiner for helpful comments on this manuscript.
We acknowledge the use of various Claude large language models by Anthropic for orchestrating batch jobs for MCMC runs, refining plotting code, assisting in literature search, and proofreading. 

\end{acknowledgments}

\section*{Data availability}
The eBOSS DR14 $P_{\mathrm{1D}}$ measurements and covariance used in this work are publicly available \citep{Chabanier:2019one}. The modified Lyman-$\alpha$ forest likelihood used in this work, including the Union3 DDE template $T=1+\epsilon R$, is publicly available at \url{https://github.com/garciaeh77/lya_emulator/tree/dde-template-injection/dde_analysis}.
The baseline $\Lambda$CDM emulator is the public \texttt{lyaemu} code \citep{Bird:2019emulator}.

\appendix
\section{Goodness-of-fit diagnostics}
\label{app:diagnostics}

In this Appendix, we present several checks that confirm and further examine the sensitivity of the full analysis of eBOSS data to DDE cosmologies studied in this work. First, we present a Fisher analysis using mock data and eBOSS covariance, and then we report a detailed breakdown of the $\chi^2$ obtained from different redshift slices in eBOSS data. 

\subsection{Fixed-template Fisher forecast}

At a fiducial emulator parameter vector, the template signal is $\mathbf{s}_{\mathrm{DDE}}=P_{\mathrm{fid}}\odot\mathbf{R}$, with
\begin{equation}
    \mathrm{S/N} = \sqrt{\mathbf{s}_{\mathrm{DDE}}^{\mathsf T}\mathbf{C}^{-1}\mathbf{s}_{\mathrm{DDE}}},
    \label{eq:sn}
\end{equation}
where $\mathbf{C}$ is the full eBOSS DR14 covariance, including off-diagonal terms \citep{Fisher:1935,Tegmark:1996bz,Tegmark:1997fisher,Chabanier:2019one}.
We obtain $\mathrm{S/N}=4.68$ for $2.6\leq z\leq4.0$ and $5.28$ over the full eBOSS redshift range at $\epsilon=1$.
This supports our finding that eBOSS has sensitivity to the predicted DDE template.
The largest single-redshift contributions in the primary range occur at $z=2.6$, $2.8$, and $3.0$, with $\mathrm{S/N}\simeq2.03$, $2.12$, and $1.96$, respectively, but no slice dominates the total.
Their weight comes mainly from the smaller eBOSS uncertainties at these redshifts, not from a substantially larger predicted response.

\subsection{Per-redshift diagnostics}

Table~\ref{tab:chi2_z} lists the per-redshift $\chi^2$ at $\epsilon=1$ and $\Delta\chi^2_z=\chi^2_z(\epsilon=1)-\chi^2_z(\epsilon=0)$ for the fixed-parameter test in Sec.~\ref{sec:results}.

\begin{table}[t]
\caption{\label{tab:chi2_z}\label{tab:eps1_dchi2}\label{tab:fixed_chi2}Per-redshift $\chi^2$ at $\epsilon=1$ using the covariance-boost matrix with the non-$\epsilon$ parameters fixed at the $\Lambda$CDM MAP (Table~\ref{tab:map}), and the change $\Delta\chi^2_z=\chi^2_z(\epsilon=1)-\chi^2_z(\epsilon=0)$.
Each redshift slice contains 35 correlated wavenumber bins, four of which are inflated by the covariance boost, so the per-redshift values are diagnostics rather than independent tests.
The total is $\chi^2=302.2$; the same vector gives $282.8$ at $\epsilon=0.5$ and $271.5$ at $\epsilon=0$.}
\begin{ruledtabular}
\begin{tabular}{c r r}
$z$ & $\chi^2(\epsilon=1)$ & $\Delta\chi^2_z$ \\
\midrule
4.0 & 65.4 & 13.4 \\
3.8 & 42.8 & 10.7 \\
3.6 & 14.3 & 4.0 \\
3.4 & 28.6 & 0.6 \\
3.2 & 16.9 & $-3.6$ \\
3.0 & 49.7 & 2.6 \\
2.8 & 41.3 & 3.7 \\
2.6 & 43.2 & $-0.8$ \\
\midrule
Total & 302.2 & 30.7 \\
\end{tabular}
\end{ruledtabular}
\end{table}

\begin{table}[t]
\caption{\label{tab:nuisance}Selected data-correction nuisance constraints from the covariance-boost chain ($2.6\leq z\leq4.0$) compared with the $z\geq2.6$ analysis of \citet{Bird:2023fps}. The broader absorber constraints in this work reflect the covariance boost, which effectively removes the four lowest-$k$ bins per redshift slice.}
\begin{ruledtabular}
\begin{tabular}{l c c}
Parameter & This work & Ref.~\cite{Bird:2023fps}, $z\geq2.6$ \\
\midrule
$a_{\mathrm{LLS}}$ & $0.258 \pm 0.083$ & $0.193 \pm 0.035$ \\
$a_{\mathrm{DLA}}$ & $-0.048 \pm 0.056$ & $-0.0028 \pm 0.0064$ \\
$f_{\mathrm{SiIII}}$ & $(8.94 \pm 0.55)\times10^{-3}$ & $(9.63 \pm 0.51)\times10^{-3}$ \\
\end{tabular}
\end{ruledtabular}
\end{table}

\section{Effective amplitudes for Pantheon+ and DES~Y5}
\label{app:epsilon_sn}

Pantheon+ and DES~Y5 produce a similar $(k,z)$ tilt with smaller amplitude \citep{Garza:2026lya}.
If $R_{\mathrm{model}}\approx\alpha R_{\mathrm{Union3}}$, those cosmologies correspond to $\epsilon\approx\alpha$.
We estimate
\begin{equation}
    \alpha = \frac{\sum R_{\mathrm{Union3}}\,R_{\mathrm{model}}}{\sum R_{\mathrm{Union3}}^{2}}
    \label{eq:alpha}
\end{equation}
using the published hydrodynamical flux-power curves in figure~9 of \citet{Garza:2026lya}, restricted to the MCMC range $2.6\leq z\leq4.0$ and $k\leq0.01\,\mathrm{s\,km^{-1}}$.
This gives $\epsilon\approx 0.36$ for Pantheon+ and $\epsilon\approx 0.71$ for DES~Y5 (Table~\ref{tab:cpl}).
After that constant rescaling, the remaining point-by-point difference $R_{\mathrm{model}}-\alpha R_{\mathrm{Union3}}$ is typically less than $10\%$ of the size of the Pantheon+ curve and less than $4\%$ of the DES~Y5 curve.
These are useful reference amplitudes, not new hydrodynamical predictions. 
Fitting the Pantheon+ and DES~Y5 responses as their own templates, as well as those of newer SNe compilations such as Unite once simulated, would provide a direct constraint on each DESI-motivated cosmology, and we leave this for future work.

\section{Full parameter posteriors}
\label{app:triangles}

This Appendix presents the complete posterior distribution for the 15 parameters varied in the primary covariance-boost analysis.
It complements figure~\ref{fig:cosmo}, which displays only $\epsilon$, $n_s$, and $A_{\mathrm P}$.
Showing the full parameter space is useful for checking whether the constraint on $\epsilon$ is driven by a degeneracy with the IGM history, feedback model, mean transmitted flux, or absorber corrections.

\begin{figure*}[t]
\includegraphics[width=\textwidth]{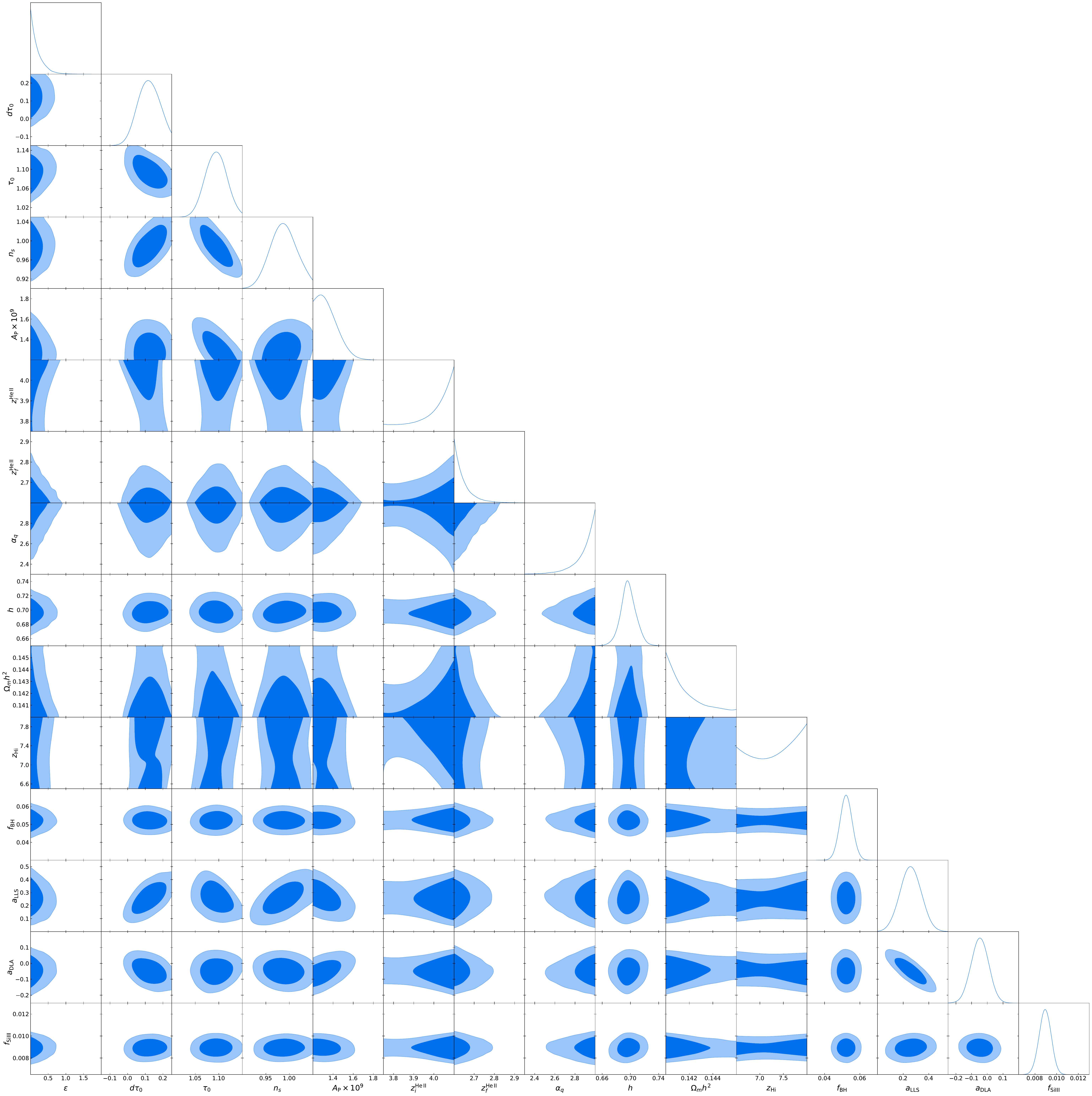}
\caption{\label{fig:app_dde_full} Marginalized one- and two-dimensional posteriors for all 15 parameters from the full MCMC analysis of Sec.~\ref{sec:results}, for $2.6\leq z\leq4.0$.
The amplitude $\epsilon$ scales the DESI DR1 CPL Union3 response of \citet{Garza:2026lya}; the remaining parameters describe the cosmology, IGM, feedback, and absorber corrections listed in Table~\ref{tab:priors}.
Inner and outer contours show the 68\% and 95\% credible levels.
Axis ranges are the emulator and prior bounds and are not extended beyond them.}
\end{figure*}

Figure~\ref{fig:app_dde_full} shows the expected correlations among several of these standard forest parameters, but no strong correlation of $\epsilon$ with any of them and no degeneracy that can reproduce the coherent scale- and redshift-dependent DDE template.
The $\epsilon$ posterior is visibly asymmetric and concentrated near its lower prior boundary, as discussed in Sec.~\ref{sec:results}, whereas the remaining marginalized posteriors are consistent with the ranges allowed by the emulator and the adopted priors.
Table~\ref{tab:map} reports both the maximum a posteriori samples and the marginalized 68\% intervals.
Compared with the $\Lambda$CDM reference chain, the cosmological and IGM best fits have not moved substantially: $n_s$, $A_{\mathrm P}$, $h$, $\tau_0$, $z_i^{\mathrm{He\,II}}$, $z_f^{\mathrm{He\,II}}$, $\alpha_q$, $z_{\mathrm{Hi}}$, and $f_{\mathrm{BH}}$ agree to within $1\sigma$.
The LLS and DLA amplitudes shift along their known degeneracy, mainly because the covariance boost removes the low-$k$ bins that constrain them (as discussed at the end of this Appendix), without pulling the other parameters with them.
For $\epsilon$ the maximum a posteriori value lies close to zero, and the posterior extends toward positive amplitudes with a long tail.

\begin{table*}[t]
\caption{\label{tab:map}Maximum a posteriori (MAP) chain samples and marginalized 68\% equal-tail constraints for the two chains used in figure~\ref{fig:cosmo}: the DDE chain uses $2.6\leq z\leq4.0$ and the $\Lambda$CDM chain $2.6\leq z\leq4.6$.
The free-$\epsilon$ column is the covariance-boost DDE chain.
The $\Lambda$CDM column is the $\epsilon=0$ reference; that chain uses the standard eBOSS covariance (no boost), so differences in $a_{\mathrm{LLS}}$ and $a_{\mathrm{DLA}}$ between the two columns mainly reflect the boosted low-$k$ bins.
The MAP is the highest-posterior sample after 30\% burn-in.
Uncertainties are \textsc{GetDist} 68\% half-widths about the marginalized median (not Hessian errors on the MAP).
Because its posterior peaks at the prior boundary, $\epsilon$ is given as one-sided upper limits: $\epsilon<0.229$ (68\%) and $\epsilon<0.572$ (95\%).
The free-$\epsilon$ $A_{\mathrm P}\times 10^9$ 95\% interval is $1.332^{+0.252}_{-0.125}$, interior to the emulator prior $\mathcal{U}[1.2,2.6]$.}
\begin{ruledtabular}
\begin{tabular}{l c c c c}
Parameter & MAP (DDE) & 68\% (DDE) & MAP ($\Lambda$CDM) & 68\% ($\Lambda$CDM) \\
\midrule
$\epsilon$ & $0.009$ & $<0.229$ & $0$ (fixed) & --- \\
$d\tau_0$ & $0.082$ & $0.120\pm 0.064$ & $0.015$ & $0.046^{+0.035}_{-0.036}$ \\
$\tau_0$ & $1.117$ & $1.094\pm 0.023$ & $1.083$ & $1.081\pm 0.019$ \\
$n_s$ & $0.973$ & $0.986\pm 0.028$ & $0.977$ & $0.985^{+0.017}_{-0.016}$ \\
$A_{\mathrm P}\times 10^{9}$ & $1.307$ & $1.332^{+0.119}_{-0.088}$ & $1.462$ & $1.457^{+0.110}_{-0.104}$ \\
$z_i^{\mathrm{He\,II}}$ & $4.076$ & $3.93^{+0.14}_{-0.36}$ & $4.099$ & $4.069^{+0.023}_{-0.052}$ \\
$z_f^{\mathrm{He\,II}}$ & $2.604$ & $2.632^{+0.055}_{-0.024}$ & $2.610$ & $2.648^{+0.084}_{-0.036}$ \\
$\alpha_q$ & $2.953$ & $2.92^{+0.06}_{-0.14}$ & $2.999$ & $2.908^{+0.069}_{-0.164}$ \\
$h$ & $0.689$ & $0.697\pm 0.011$ & $0.701$ & $0.695\pm 0.009$ \\
$\Omega_m h^2$ & $0.1401$ & $0.1414^{+0.0023}_{-0.0010}$ & $0.1457$ & $0.1430\pm 0.0021$ \\
$z_{\mathrm{Hi}}$ & $7.76$ & $7.41^{+0.45}_{-0.64}$ & $7.93$ & $7.83^{+0.13}_{-0.25}$ \\
$f_{\mathrm{BH}}$ & $0.0521$ & $0.0521\pm 0.0035$ & $0.0505$ & $0.0513\pm 0.0034$ \\
$a_{\mathrm{LLS}}$ & $0.269$ & $0.258\pm 0.083$ & $0.163$ & $0.193\pm 0.033$ \\
$a_{\mathrm{DLA}}$ & $-0.065$ & $-0.048\pm 0.056$ & $0.0015$ & $-0.0036\pm 0.0056$ \\
$f_{\mathrm{SiIII}}\times 10^{3}$ & $9.10$ & $8.94\pm 0.55$ & $9.58$ & $9.61\pm 0.50$ \\
\end{tabular}
\end{ruledtabular}
\end{table*}

Finally, we discuss additional aspects of parameter degeneracies we observe in the posteriors. In particular, the LLS and DLA amplitudes are strongly degenerate because their flux-power templates have similar shapes, so the chain can move along the $a_{\mathrm{LLS}}$--$a_{\mathrm{DLA}}$ degeneracy while leaving the cosmological parameters nearly unchanged. These corrections act mainly on large scales, so much of the information on them comes from the lowest-$k$ bins that the covariance boost effectively removes, whereas the $\Lambda$CDM reference chain uses the standard covariance.
The shifts in $a_{\mathrm{LLS}}$ and $a_{\mathrm{DLA}}$ between the two chains, and the broader $a_{\mathrm{DLA}}$ posterior in the boosted chain ($\sigma=0.056$ versus $0.0056$), therefore reflect the loss of those bins rather than the template amplitude.
The remaining data-correction parameters, including Si\,\textsc{iii}, are consistent with \citet{Bird:2023fps} (Table~\ref{tab:nuisance}).

Larger correlations occur among the usual mean-flux, thermal-history, feedback, and absorber parameters, as expected in a forest analysis, but they do not reproduce the Union3 pattern.
A change in $\tau_0$ or $d\tau_0$ mainly rescales the transmitted-flux amplitude, a change in $n_s$ tilts $P_{\mathrm{1D}}$ in nearly the same way at every redshift, and a change in $A_{\mathrm P}$ rescales the overall power.
The helium-reionization redshifts and $\alpha_q$ act mainly through the thermal history and therefore through small-scale smoothing, while the LLS and DLA amplitudes add a smooth large-scale correction.
None of these effects produces a sign change in $k$ that evolves with redshift, whereas the simulated flux-power response does, because it records a changed expansion history acting through growth, peculiar velocities, temperature, and residual H\,\textsc{i} together.
If that response were only a mean-flux or primordial-tilt change, $\epsilon$ would be absorbed by $\tau_0$ or $n_s$; the posterior does not do that.

\bibliographystyle{apsrev4-2}
\bibliography{references}

\end{document}